\documentclass[11pt,a4paper]{article}
\usepackage[margin=25mm,top=23mm,bottom=23mm,footskip=12mm]{geometry}
\usepackage[T1]{fontenc}
\usepackage{newtxtext}
\usepackage{amsmath}
\usepackage{newtxmath}
\usepackage{graphicx,microtype,xcolor}
\usepackage{tikz}
\usetikzlibrary{arrows.meta}
\usepackage[super,sort&compress]{natbib}
\setcitestyle{super,comma}
\usepackage{setspace}
\usepackage{needspace}
\usepackage[unicode,hidelinks,
 pdfauthor={Qinghao Yan},pdftitle={From self-organized criticality to self-organized structure}]{hyperref}
\usepackage{bookmark}

\newcounter{lastreference}

\title{\bfseries From self-organized criticality to self-organized structure}
\author{Qinghao Yan\textsuperscript{1,2,*}\\
  \small\textsuperscript{1}Institute of Modern Physics, Fudan University, Shanghai 200433, China.\\
  \small\textsuperscript{2}Sunup Fusion, Shanghai 200433, China.\\
  \small\textsuperscript{*}Correspondence to \href{mailto:yanqh@fudan.edu.cn}{yanqh@fudan.edu.cn}.}
\date{}

\begin{document}
\pdfbookmark[0]{Article}{article}
\maketitle
\onehalfspacing

\noindent\textbf{In the Abelian sandpile, a classic model of self-organized criticality, a single grain can trigger an avalanche.\cite{bak,dhar} Grains usually escape through fixed drains.\cite{jarai,redig} Here we let recent activity attract the very drains that suppress it. We show that under uniform random driving and delayed feedback, these mobile drains self-organize into travelling bands with a characteristic spacing. The gaps between bands allow avalanches to spread further, increasing internal grain transport without changing the mean outflow. Using OpenAI's geometric pricing framework for tensors,\cite{openai} we identify the price of sandpile addition with the pile's configurational entropy.\cite{majumdar,yan} Changes in this price reveal how the drain distribution shapes toppling activity. By coupling this spatial response to the memory of past activity, we capture the initial spacing of these bands and accurately predict their oscillation periods. Memory emerges as a key ingredient in this delayed negative feedback and as a way to steer the bands. These findings may offer insights into biological regulation and load balancing in artificial neural networks.}\par

\medskip
\noindent In the two-dimensional Abelian sandpile, an avalanche unfolds in waves of topplings.\cite{iva} In earlier work, we showed that a single drain at a distance $r$ from a fixed source introduces a characteristic wave area of order $r^2$.\cite{yan} The drain position thus set a characteristic scale for the area covered by a single toppling wave. This raises an intriguing question---\emph{can a system known for scale invariance spontaneously develop a pattern with a characteristic spacing?}\cite{dhargrowing}

Feedback between activity and dissipation offers one route to spontaneous scale selection. When drains move towards recently active sites, \emph{activity effectively recruits its own suppression}. Similar feedback occurs in the brain and in artificial neural networks. In larval zebrafish, microglial processes approach active neurons, whose activity declines after contact.\cite{li} Microglia also mediate negative feedback on neuronal activity in mice.\cite{badimon} During DeepSeek-V3 training, a mixture-of-experts router uses recent computational loads to steer tokens away from overloaded experts.\cite{wang,deepseek} Such feedback often involves a delay, which can generate travelling patterns in chemical and colloidal systems,\cite{bertram,tarama} induce stop-and-go waves in traffic models\cite{orosz} and help explain the formation of $E\times B$ staircases in magnetized plasmas.\cite{kosuga}

We study delayed feedback in the Abelian sandpile, where simple local rules generate avalanches across many scales. The same rules let us measure internal transport simply by counting topplings. Between avalanches, a fixed number of drains move preferentially towards sites that have toppled recently. Each drain suppresses activity locally, changing where other drains are drawn next. Under uniform random driving, this indirect coupling organizes the drains into travelling bands and enhances internal transport. Using geometric tensor pricing,\cite{openai,yan} we show how the same spatial response that governs grain transport also helps select the band spacing. Once the bands form, manipulating memory can steer their propagation. For example, reordering past activity records can reverse a travelling density wave.

\section*{From fixed to adaptive dissipation}
\addcontentsline{toc}{section}{From fixed to adaptive dissipation}

We seek a simple rule that steers drains towards hotspots using only local information. Each site records its own topplings. To propose a move, a drain reads only the activity records of its four nearest neighbours (\hyperlink{display1}{Fig.~1a}).

\begin{list}{\textbullet}{\setlength{\leftmargin}{1.35em}\setlength{\labelwidth}{0.9em}\setlength{\labelsep}{0.45em}\setlength{\topsep}{2pt}\setlength{\partopsep}{0pt}\setlength{\itemsep}{4pt}\setlength{\parsep}{0pt}}
\item \textbf{Conservation.} We distribute a fixed number $N=L^2/16$ of drains at random on a periodic $L\times L$ square lattice. Moving a drain leaves all grains in place. Ordinary sites topple at four grains and drain sites at five. Both send one grain to each neighbour, with the drain losing the fifth grain.\cite{dhar,redig} An avalanche of $S$ topplings therefore generates exactly $4S$ internal grain transfers.

\item \textbf{Separation of avalanches and drain motion.} Each sweep consists of $N$ random updates. At each update, we either add a grain at a uniformly random site (probability $p=1/8$) or select a random drain to attempt a step. Drains remain fixed during avalanches. Moves must preserve stability and single occupancy (Methods).

\item \textbf{Local memory.} Let $v_t(y)$ denote the number of topplings at site $y$ during sweep $t$. A memory kernel $w_j$ weights past activity by its age $j$, giving the activity score
\[
 A_t(y)=\sum_{j\geq 1}w_j v_{t-j}(y).
\]
The score remains fixed throughout each sweep. The simplest kernel assigns equal weight to all topplings in the preceding 256 sweeps (\hyperlink{display1}{Fig.~1b}).

\item \textbf{Feedback strength.} A drain at $x$ proposes a step towards a neighbour $y$ with probability
\[
 Q_t(x,y)\propto\exp[\beta A_t(y)]\quad (y\sim x).
\]
At $\beta=0$, drains remain mobile and propose all four directions with equal probability. Increasing $\beta$ strengthens their preference for active sites. An extra toppling at $y$ recorded $j$ sweeps ago multiplies the odds of proposing $y$ over any other neighbour by $e^{\beta w_j}$.
\end{list}

There is no direct attraction between drains. The rule prescribes neither a direction of propagation nor a spacing between bands.

\section*{Self-organization of travelling bands}
\addcontentsline{toc}{section}{Self-organization of travelling bands}

Under uniform random driving, initially scattered drains spontaneously organize into travelling bands (\hyperlink{display1}{Fig.~1c,d}). Although each drain responds only to its four nearest neighbours, collective motion extends over tens of lattice sites. These density waves persist across many avalanches, each of which can contain several classical toppling waves.\cite{iva}

As the bands travel across the pile, the drain density at a fixed location rises and falls repeatedly. With strong feedback ($\beta=0.30$) and a 256-sweep rectangular memory, both local drain density and toppling activity exhibit oscillations with a characteristic period of $\sim$370 sweeps (\hyperlink{display1}{Fig.~1e}). The bands gradually grow farther apart (\hyperlink{display4}{Fig.~4b}), yet their spacing depends only weakly on system size. In a separate comparison at fixed observation times, the dominant spacing varies only from 54 to 57 sites as the lattice side length increases fourfold (\hyperlink{display2}{Fig.~2a}). \emph{The system spontaneously selects a characteristic wavelength and oscillation period while avalanche sizes continue to span several orders of magnitude.}

Large avalanches become more frequent with stronger feedback (\hyperlink{display2}{Fig.~2b}) and carry a growing share of internal transport as the bands develop (Extended Data Fig.~\ref{ed:avalanche}g,h). Although individual drains suppress activity locally, strong feedback ($\beta=0.30$) raises internal grain transport by a factor of more than four compared with the unbiased level ($\beta=0$). At $L=1{,}024$ and $\beta=0.30$, only 2.8\% of additions trigger avalanches with $S\geq1{,}024$. These rare events account for 74\% of the transport increase relative to $\beta=0$ (\hyperlink{display2}{Fig.~2b,c}).
The contrast between banded and shuffled layouts helps explain the enhanced internal transport (\hyperlink{display2}{Fig.~2d,e}). In the gaps between bands, avalanches encounter fewer drains and can spread further, consistent with local activity measurements across five system sizes (Extended Data Fig.~\ref{ed:avalanche}i and \hyperlink{localcheck}{Supplementary Note~5}).

\Needspace{8\baselineskip}
\section*{Unifying transport and scale selection}
\addcontentsline{toc}{section}{Unifying transport and scale selection}

These observations raise three questions.
\begin{list}{\textbullet}{\setlength{\leftmargin}{1.35em}\setlength{\labelwidth}{0.9em}\setlength{\labelsep}{0.45em}\setlength{\topsep}{2pt}\setlength{\partopsep}{0pt}\setlength{\itemsep}{1pt}\setlength{\parsep}{0pt}}
\item How can we quantify internal grain transport?
\item What sets the spacing between the self-organized bands?
\item Why does the band pattern oscillate with a characteristic period?
\end{list}

We address these questions by coupling the spatial response obtained from geometric pricing to a conserved field equation for drain motion (Extended Data Fig.~\ref{ed:theorymap}).

For a fixed layout $n$, let $n_x=1$ at drains and zero elsewhere. The toppling matrix $K_n=\mathcal L+\operatorname{diag}n$ combines the positive lattice Laplacian $\mathcal L$ with local dissipation. As $\det K_n$ counts recurrent configurations,\cite{dhar,majumdar} the geometric price of sandpile addition $H(n)=\log_2\det K_n$ equals the configurational entropy in bits.\cite{yan,strassen,openai} Entropy changes on adding dissipation channels or bonds determine the Green function $G_n=K_n^{-1}$ (Methods). Its entry $G_n(y,x)$ gives the mean number of topplings at $y$ per grain added at $x$.\cite{dhar,redig} An extra dissipation channel at $x$ raises the entropy by $\log_2[1+G_n(x,x)]$ bits.\cite{piroux} If the increase is one bit, the original pile averages one toppling at $x$ per grain added there.

A grain added at $x$ triggers $U_x=\sum_y G_n(y,x)$ topplings on average. By symmetry, uniform driving produces $U_x/L^2$ topplings at $x$ per grain (\hyperlink{display2}{Fig.~2d}).\cite{dhar,redig} At drain density $\rho_0=N/L^2$, grain balance gives the exact decomposition of the mean avalanche size $C_{\rm fix}(n)=L^{-2}\sum_x U_x$ (Methods)
\begin{equation}
 C_{\rm fix}(n)=
 \frac{1}{\rho_0}
 +\frac{1}{L^2}\sum_{\langle x,y\rangle}(U_x-U_y)^2
 +\frac{1}{L^2}\sum_{x:\,n_x=1}\left(U_x-\frac{1}{\rho_0}\right)^2 .
 \label{eq:fixed}
\end{equation}
Equation~(\ref{eq:fixed}) separates the baseline $1/\rho_0=16$ set by drain density from two additional transport costs arising from net grain flows and unequal drain loads. For one grain added per site on average, $U_x-U_y$ is the mean net flow from $x$ to $y$. Each nearest-neighbour bond $\langle x,y\rangle$ enters once. Internal transfers average $4C_{\rm fix}$ per grain.

\hyperlink{display2}{Figure~2d--f} illustrates how this decomposition can be used to quantify the effect of drain clustering on transport.
At $L=256$, we froze the drain layouts formed with and without feedback. The banded layouts still supported about four times as much internal transport. Equation~(\ref{eq:fixed}) shows that about 80\% of this difference comes from stronger net flows between neighbouring sites. The remaining 20\% comes from uneven dissipation across drains. Shuffling the drains restored the unbiased level.

Geometric pricing also predicts this unbiased level. At $\beta=0$, each layout $n$ carries stationary weight $2^{H(n)}$ (Methods).\cite{dhar} For $N$ drains, the uniform ensemble of recurrent height--layout pairs has entropy $H_N=\log_2\!\bigl(\sum_{n:\,\sum_x n_x=N}2^{H(n)}\bigr)$ in bits. The mean avalanche size satisfies the exact identity (\hyperlink{static}{Supplementary Note~1})
\begin{equation}
 \mathbb E_N S=1+2^{H_{N+1}-H_N}.
 \label{eq:mean}
\end{equation}
Grain balance requires one dissipative toppling per added grain on average. The entropy difference fixes the mean number of ordinary topplings. For the unbiased pile in \hyperlink{display2}{Fig.~2c}, equation~(\ref{eq:mean}) predicts 24.076 topplings per added grain, in close agreement with the measured value of 24.078.

The same layout weights determine how activity decays with distance from the source. To calculate the bulk response, we allow $N$ to fluctuate at fixed mean density while keeping it fixed in simulations (Methods and \hyperlink{neutral}{Supplementary Note~2}). This yields an effective dissipation $\theta$. At small wavenumber $q=|\mathbf k|$, the averaged Green function in Fourier space takes the screened form\cite{jarai,driving}
\begin{equation}
 \bar G(q)\simeq\frac{1}{\theta+q^2},\qquad
 \bar S_0=\bar G(0)=\frac{1}{\theta}=\xi^2.
 \label{eq:screening-length}
\end{equation}
At $q=0$, $\bar G(0)$ counts all topplings, giving the bulk mean avalanche size $\bar S_0$ for unbiased motion. This recovers the scaling $\bar S_0\propto\xi^2$ known for uniformly dissipative sandpiles.\cite{driving,vespignani} The screening length $\xi$, analogous to the Debye length in a plasma,\cite{chen} is about 4.9 lattice spacings at $\rho_0=1/16$.

For a uniform grain input of $j_0=p\rho_0$ per site per sweep, equation~(\ref{eq:screening-length}) gives a mean toppling rate $v_0=j_0\bar S_0=j_0/\theta(\rho_0)$. This relation also reveals how drain motion feeds back on activity. When drains accumulate in regions of high activity, the resulting increase in local dissipation suppresses further activity.
To describe this feedback, we extend the screened response to a spatially varying drain density $\rho$. We evaluate $\theta$, the chemical potential $\mu$ and the initial mobility $M$ using the unbiased pile at the local density (Methods). The coupled field equations are
\begin{subequations}\label{eq:pde}
\begin{align}
 \partial_t\rho &= \nabla\cdot\bigl\{M(\rho)\nabla[\mu(\rho)-2\beta A]\bigr\},\label{eq:pde-density}\\
 \bigl[-\nabla^2+\theta(\rho)\bigr]v &= j_0,\label{eq:pde-activity}\\
 A(\mathbf x,t) &= \int_0^\infty w(\tau)\,v(\mathbf x,t-\tau)\,\mathrm d\tau .\label{eq:pde-memory}
\end{align}
\end{subequations}
The drain distribution determines the toppling rate $v$ (\ref{eq:pde-activity}). The memory kernel $w(\tau)$ weights past activity by age to generate the score $A$ (\ref{eq:pde-memory}), which in turn guides drain motion (\ref{eq:pde-density}, Extended Data Fig.~\ref{ed:feedbackmap}). As in the Cahn--Hilliard equation, the dynamics conserve the total number of drains.\cite{cahnhilliard,cahn} Here $\mu'(\rho)>0$, so diffusion smooths density variations, whereas delayed attraction can destabilize the uniform state.

To isolate the role of transport in scale selection, we linearize equation~(\ref{eq:pde-activity}) about $(\rho_0,v_0)$. For a Fourier mode with wavevector $\mathbf k$,
\begin{equation}
 \delta v_{\mathbf k}=-r(q)\,\delta\rho_{\mathbf k},\qquad
 r(q)=\frac{v_0\theta'}{\theta+q^2}\simeq v_0\theta'\bar G(q).
 \label{eq:feedback}
\end{equation}
Here $\theta$ and $\theta'=\mathrm d\theta/\mathrm d\rho$ are evaluated at $\rho_0$. The net flow between neighbours equals the difference in their toppling rates. In the continuum, the flow per unit input in equation~(\ref{eq:fixed}) becomes $-\nabla(v/j_0)$. The gradient contributes a factor of $q$, so for equal-amplitude density modes the squared net flow scales as $q^2r(q)^2\propto q^2/(\theta+q^2)^2$. Long waves produce weak gradients, whereas short waves barely affect toppling rates. The squared net flow therefore peaks at $\lambda_{\rm peak}=2\pi\xi\simeq30.8$ sites, marking the length scale favoured by grain transport independently of memory (\hyperlink{display4}{Fig.~4a}).

However, this peak is broad, and memory helps determine which wavelength grows fastest. The stronger the feedback, the further the selected wavelength shifts away from $\lambda_{\rm peak}$ (\hyperlink{display4}{Fig.~4b}). To understand how this shift arises, we linearize equation~(\ref{eq:pde}) for modes $e^{st}$ with $s=\sigma+\mathrm{i}\omega$, obtaining the dispersion relation (Methods)
\begin{equation}
 s=-q^2\left[D+2\beta M r(q)\,\widehat w(s)\right].
 \label{eq:kernel}
\end{equation}
Here $\sigma$ is the growth rate, $\omega$ the angular frequency and $D=M(\rho_0)\mu'(\rho_0)$ the collective diffusivity. The feedback term couples the spatial response $r(q)$ to the temporal response $\widehat w(s)$, the Laplace transform of the memory kernel.\cite{bernard} Geometric pricing and memory thus determine the spatial and temporal components of the feedback, respectively. Instantaneous feedback of equal total weight $W=\widehat w(0)>0$ damps all non-uniform modes. With memory, a fading hotspot can still attract drains. This delay can amplify oscillations.\cite{tarama}
For $\max_q\sigma>0$, the fastest-growing mode predicts the initial spacing $2\pi/q$ and period $2\pi/|\omega|$.\cite{cross} For quantitative predictions, we use the discrete dispersion relation accounting for the once-per-sweep update of activity scores (Methods, equation~(\ref{eq:pole})). We verified the finite-lattice identities and key steps of the dispersion derivation in Lean (\hyperlink{proofcheck}{Supplementary Note~5} and Supplementary Code~1).

To test whether the theory predicts the spontaneous selection of band spacing, we let the sandpile and the nonlinear field (equation~(\ref{eq:pde})) evolve independently from a shared density history. At $\beta=0.175$, bands formed in different places but both spectra peaked near 38 sites (\hyperlink{display3}{Fig.~3a,b} and Supplementary Video~1). At $\beta=0.10$, fluctuations faded only in the field (\hyperlink{display3}{Fig.~3b,c}).
At $\beta=0.30$, linear theory predicted an initial wavelength of 35.6 sites, close to the observed 36.6. \emph{The nonlinear field also captured the subsequent coarsening} (\hyperlink{display4}{Fig.~4b} and Extended Data Table~\ref{ed:spacingtable}). Across 17 feedback strengths with interior spectral peaks, the nonlinear field reduced the mean absolute relative error in the later band spacing from 11.4\% for the linearized field to 3.4\% (\hyperlink{display4}{Fig.~4b} and Methods).
We then tested the dispersion relation by releasing waves of prescribed wavelength. Across 54 conditions, the median absolute relative error in the predicted period was 0.68\% (\hyperlink{display4}{Fig.~4c,d}). Linear theory overestimated growth rates (\hyperlink{display4}{Fig.~4f}) but located the peak within one sampled mode in all nine wavelength scans (\hyperlink{display4}{Fig.~4e}).

\section*{Memory shapes oscillations and transport}
\addcontentsline{toc}{section}{Memory shapes oscillations and transport}

The temporal response in equation~(\ref{eq:kernel}) depends on how past activity is remembered. We compared three memory kernels with identical total weight and mean age (\hyperlink{display1}{Fig.~1b}). The kernels assign equal, exponentially decaying or initially increasing and then decreasing weights to past activity.\cite{shishi} All three kernels respond identically to steady and linearly varying activity but differ in their response to oscillations.
For an oscillation to grow, delayed attraction must overcome diffusion. At onset, the continuous dispersion relation~(\ref{eq:kernel}) requires $\operatorname{Re}\widehat w(\mathrm{i}\omega)<0$. Rectangular and two-stage memory can meet this condition. One-stage memory cannot (\hyperlink{continuum}{Supplementary Note~2}).
Consistent with this prediction, at $\beta=0.30$, only rectangular and two-stage memory sustained bands in both the sandpile and the nonlinear field (\hyperlink{display1}{Fig.~1e,f}). The two memories produced the same initial band spacing in the $L=512$ piles but different degrees of subsequent coarsening. The nonlinear field predicted the late-time band spacing reasonably well for both kernels, with a consistent upward bias (Extended Data Table~\ref{ed:spacingtable}).
Across all 18 feedback strengths, oscillatory power and internal transport were highest with rectangular memory, intermediate with two stages and lowest with one (Extended Data Fig.~\ref{ed:avalanche}a,b,d,e, \hyperlink{matched}{Supplementary Note~5}).

\section*{Controlling band motion through memory}
\addcontentsline{toc}{section}{Controlling band motion through memory}

Even when all records carry equal weight, the order in which they are forgotten can steer travelling bands. Reordering the records in a rectangular window leaves the initial attraction unchanged at every site.
After bands formed spontaneously at $\beta=0.145$, we made three copies of each of 168 piles. We exchanged either the middle or the outer quarters of the records, leaving one copy unchanged (\hyperlink{display5}{Fig.~5a}). With identical random draws, all three copies made the same moves and recorded the same topplings throughout the first sweep.
Only the end exchange made the newest record expire first. The original travelling mode then showed net backward motion in 70.8\% of piles, compared with 4.8\% after the middle exchange and 3.6\% without intervention (\hyperlink{display5}{Fig.~5a,c}). In the example shown in \hyperlink{display5}{Fig.~5b,d}, the wave nearly vanished before re-emerging in the opposite direction.
The direction of motion depends on where attraction fades first. Forgetting activity ahead of a travelling band weakens the forward pull, whereas forgetting activity behind it favours forward motion (\hyperlink{display5}{Fig.~5e} and \hyperlink{sweep}{Supplementary Note~3}). In a variant of the model, local bursts of topplings triggered memory reordering and signalling between neighbouring sites. Bands could then reverse without external intervention (Extended Data Fig.~\ref{ed:relay}, \hyperlink{relay}{Supplementary Note~4} and Supplementary Video~2).

\section*{Discussion}
\addcontentsline{toc}{section}{Discussion}

Drains shape individual avalanches, and avalanches in turn organize the drains into travelling bands (\hyperlink{display1}{Fig.~1c,d}). Under uniform random driving, with no imposed direction or rhythm, this self-organized structure develops a characteristic spacing and period even as avalanche sizes span a broad range (Figs.~\hyperlink{display1}{1e} and \hyperlink{display2}{2a,b}). Remarkably, this spatial organization enhances internal grain transport while leaving the mean outflow unchanged (\hyperlink{display2}{Fig.~2c--e}).

Geometric pricing connects grain transport to the spontaneous selection of a characteristic wavelength. Changes in geometric price reveal how a fixed drain layout redistributes toppling activity.\cite{yan} Each toppling transfers grains and leaves a record that guides future drain motion. Coupling this spatial response to drain motion and memory yields a dispersion relation without fitting to the observed waves. Linear theory captures the initial band spacing, accurately predicts oscillation periods at prescribed wavelengths and estimates how fast coherent modes grow or decay. The nonlinear field further captures the subsequent coarsening of the band pattern (\hyperlink{display4}{Fig.~4}). More generally, measuring the spatial response of a system with fixed dissipative sites may help predict the patterns that emerge when those sites become mobile.
Memory influences both the formation and the subsequent evolution of collective patterns. Even with the same total weight and mean age, different memory kernels produce markedly different oscillations and transport. Once bands have formed, simply reordering the stored records can reverse their propagation without changing the initial attraction at any site (\hyperlink{display5}{Fig.~5}).

We have shown how travelling bands can emerge when activity attracts its own suppression through delayed negative feedback. More broadly, the interplay between memory and negative feedback may govern the emergence of collective behaviour in a wide range of adaptive systems.

\clearpage
\begingroup
\small\setstretch{1.12}
\renewcommand{\refname}{References}
\pdfbookmark[0]{References}{refs}

\endgroup

\begingroup
\setstretch{1.12}
  \clearpage
  \pdfbookmark[1]{Figure 1}{fig1}\hypertarget{display1}{}%
  {\noindent\makebox[\linewidth][c]{%
    \includegraphics[width=178mm,height=168mm,keepaspectratio]{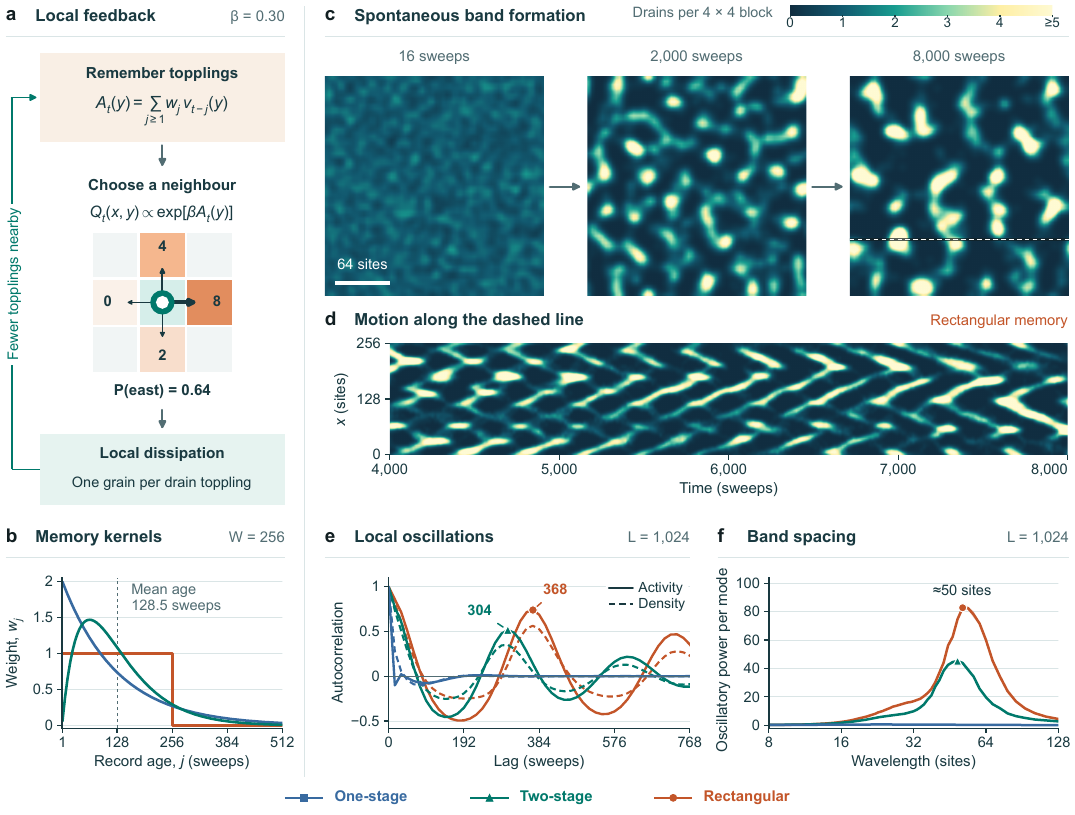}}\par}%
  \vspace{4mm}\noindent\textbf{Fig.~1 \textbar\ }\textbf{Past activity guides mobile drains and gives rise to travelling bands.}
\textbf{a}, A toppling at $y$ recorded $j$ sweeps ago adds $w_j$ to its score. The ring marks a drain and the numbers give neighbouring scores. The probability of proposing the eastern site is $e^{2.4}/(1+e^{0.6}+e^{1.2}+e^{2.4})$.
\textbf{b}, Memory kernels of equal total weight 256 and mean age 128.5 sweeps (dashed line).
\textbf{c}, Drain counts per $4\times4$ block after feedback begins ($L=256$, rectangular memory).
\textbf{d}, Motion along the dashed line in \textbf{c}, chosen after the run. No direction was imposed. A Gaussian of standard deviation four sites smooths \textbf{c} and \textbf{d} for display.
\textbf{e}, Unfiltered autocorrelations of local toppling activity (solid) and drain density (dashed). The first return peaks in activity (symbols) occur at 368 and 304 sweeps for rectangular and two-stage memory, respectively.
\textbf{f}, Oscillatory power per drain density mode within each radial shell, summed over periods of 128--1,024 sweeps. Shading extends one standard error of the mean (s.e.m.) above and below each curve. Symbols mark the peaks at 51.2 and 48.8 sites for rectangular and two-stage memory, respectively. Rectangular and two-stage memories produce similar band spacings but distinct oscillation periods. Panels \textbf{e} and \textbf{f} average the same five matched sets of piles at $L=1{,}024$. All panels use $\beta=0.30$.

  \clearpage
  \pdfbookmark[1]{Figure 2}{fig2}\hypertarget{display2}{}%
  {\noindent\makebox[\linewidth][c]{%
    \includegraphics[width=178mm,height=168mm,keepaspectratio]{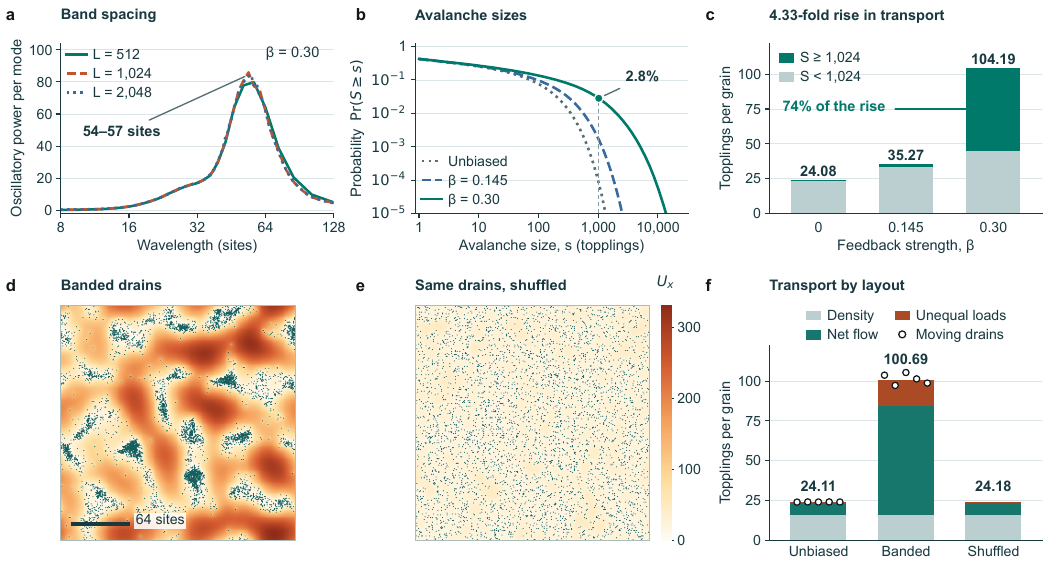}}\par}%
  \vspace{4mm}\noindent\textbf{Fig.~2 \textbar\ }\textbf{Spatial organization enhances transport while avalanche sizes remain broadly distributed.}
\textbf{a}, Oscillatory power per drain density mode within each radial shell, summed over periods of 128--1,024 sweeps. At $\beta=0.30$, the peaks lie at 54--57 sites for $L=512$, 1,024 and 2,048 (five independent piles per size).
\textbf{b}, Fraction of additions with at least $s$ topplings, pooled over five $L=1{,}024$ piles per condition.
\textbf{c}, Mean topplings per grain in the same piles. At $\beta=0.30$, avalanches with $S\geq1{,}024$ occur after only 2.8\% of additions (dot in \textbf{b}) but account for 74\% of the transport increase relative to $\beta=0$.
\textbf{d}, \textbf{e}, Mean avalanche size $U_x$ for additions at $x$ with drains (dots) fixed in bands ($L=256$, $\beta=0.30$) or randomly shuffled.
\textbf{f}, Stacked bars show the contributions to $C_{\rm fix}$ in equation~(\ref{eq:fixed}) (five $L=256$ piles per condition, 16 layouts per pile). Open circles show individual measurements with moving drains. The shuffled control uses fixed layouts only. Measurements in \textbf{a}--\textbf{c} and \textbf{f} cover sweeps 4,097--8,192 with rectangular memory and no directional bias. See Extended Data Fig.~\ref{ed:avalanche}c,g--i for size, time and local density comparisons.

  \clearpage
  \pdfbookmark[1]{Figure 3}{fig3}\hypertarget{display3}{}%
  {\noindent\makebox[\linewidth][c]{%
    \includegraphics[width=178mm,height=168mm,keepaspectratio]{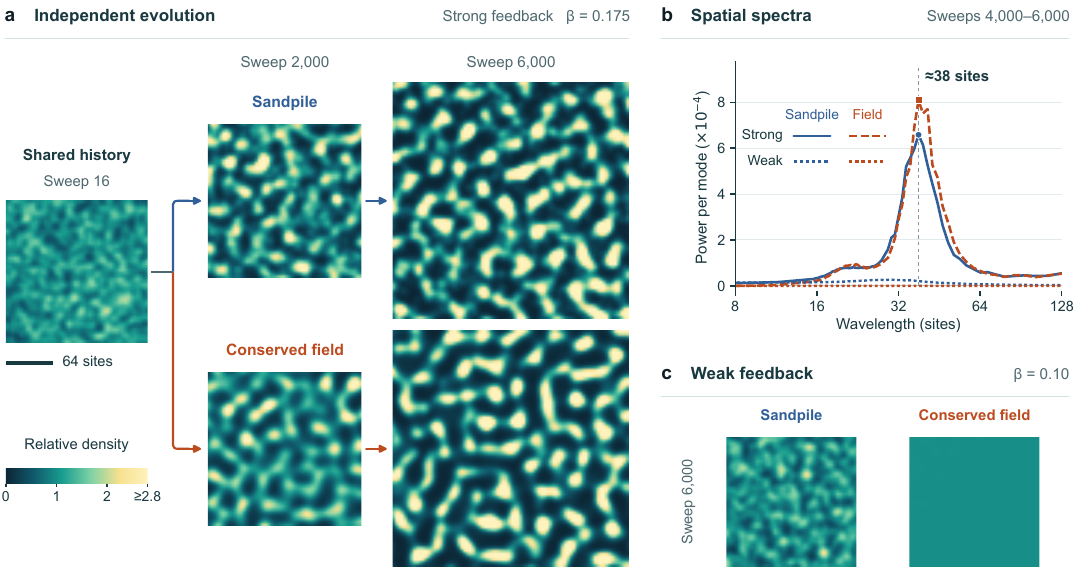}}\par}%
  \vspace{4mm}\noindent\textbf{Fig.~3 \textbar\ }\textbf{The sandpile and the conserved field select the same band spacing.}
\textbf{a}, Under strong feedback ($\beta=0.175$), the sandpile and the field evolve independently from a shared density history ending at sweep 16. No direction was imposed. Larger snapshots show a wider region at the same magnification.
\textbf{b}, Unfiltered spatial power per mode, averaged over 63 full-lattice maps ($L=1{,}024$) between sweeps 4,000 and 6,000. Both strong-feedback spectra peak near 38 sites (vertical line). Dotted curves show weak feedback ($\beta=0.10$). The weak-feedback field spectrum lies close to zero over the wavelengths shown.
\textbf{c}, At sweep 6,000 under weak feedback, the field is nearly uniform while the sandpile still fluctuates. Colours in \textbf{a} and \textbf{c} show drain density relative to its spatial mean. Supplementary Video~1 shows both feedback strengths.

  \clearpage
  \pdfbookmark[1]{Figure 4}{fig4}\hypertarget{display4}{}%
  {\noindent\makebox[\linewidth][c]{%
    \includegraphics[width=89mm,height=168mm,keepaspectratio]{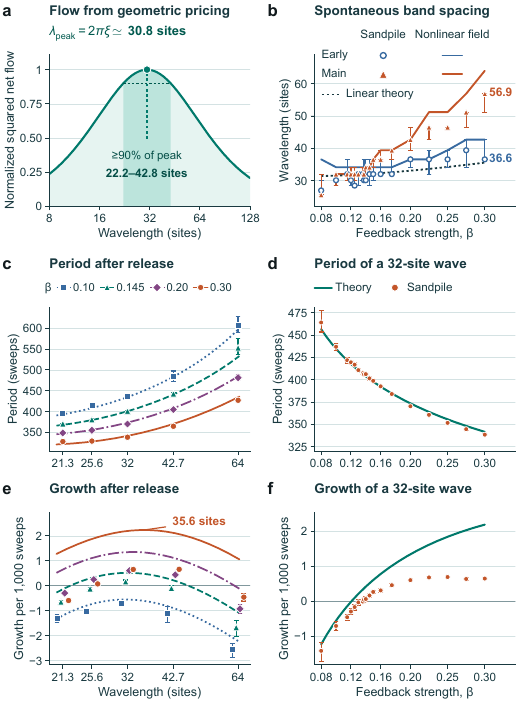}}\par}%
  \vspace{4mm}\noindent\textbf{Fig.~4 \textbar\ }\textbf{Spatial transport, spontaneous band spacing and wave dispersion.}
\textbf{a}, Squared net flow for equal-amplitude drain density waves, normalized to its maximum at 30.8 sites. Dark shading marks responses within 10\% of the maximum.
\textbf{b}, Dominant band spacing in five uniformly driven piles ($L=512$, symbols) and the nonlinear field (solid lines) in the early window (sweeps 1--2,048, blue) and the main window (sweeps 4,097--8,192, orange). Bars span individual pile peaks. The dotted curve gives the wavelength of the fastest-growing or least-damped linear oscillatory mode. The linearized field used for the finite-time comparison is not shown. At $\beta=0.08$ the later field spectrum peaks at the box size, outside the plotted range.
\textbf{c}, \textbf{e}, Oscillation period and coherent growth rate as functions of wavelength at four representative feedback strengths.
\textbf{d}, \textbf{f}, The same quantities as functions of feedback strength for a 32-site wave.
In \textbf{c}--\textbf{f}, measurements follow removal of a travelling bias with a period of 352 sweeps ($L=128$). Lines show linear predictions, symbols show simulations and bars give pointwise 95\% bootstrap intervals. Each point uses 128 independent preparations except at a wavelength of 64 sites ($n=8{,}192$ at $\beta=0.100$, 3,072 at 0.125 and 1,024 otherwise). Symbols in \textbf{e} are offset horizontally for clarity. Panels \textbf{b}, \textbf{d} and \textbf{f} share 18 feedback strengths. The periods in \textbf{c} and \textbf{d} refer to a single mode, whereas \hyperlink{display1}{Fig.~1e} measures the local recurrence of freely evolving bands.

  \clearpage
  \pdfbookmark[1]{Figure 5}{fig5}\hypertarget{display5}{}%
  {\noindent\makebox[\linewidth][c]{%
    \includegraphics[width=178mm,height=168mm,keepaspectratio]{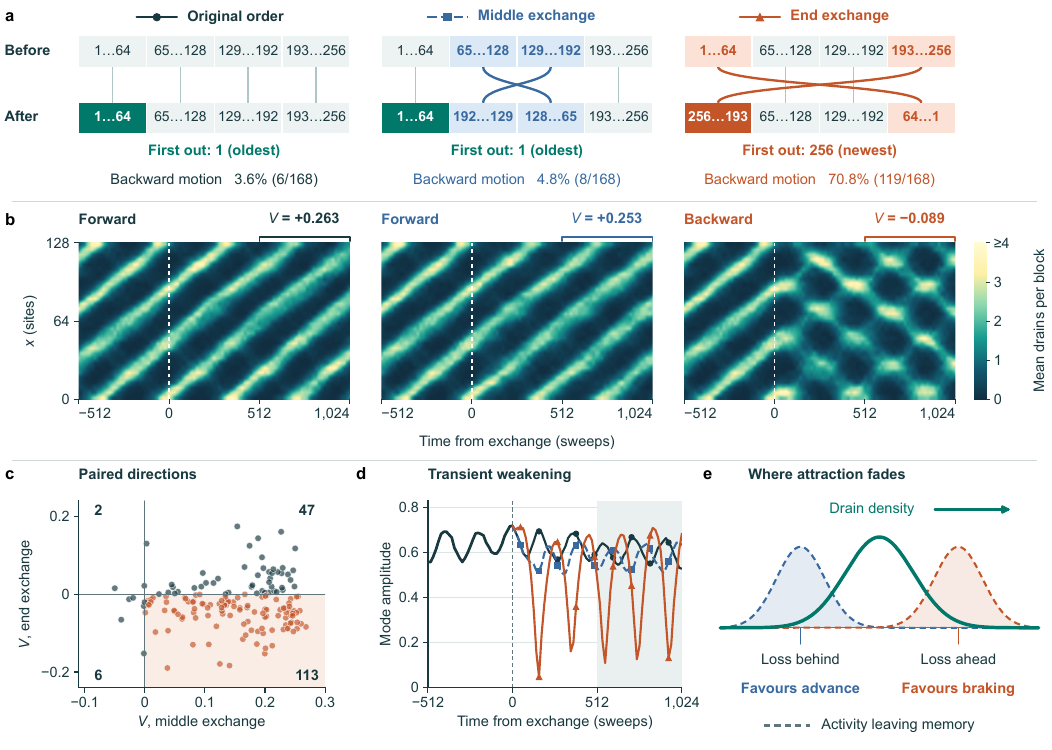}}\par}%
  \vspace{4mm}\noindent\textbf{Fig.~5 \textbar\ }\textbf{Reordering activity records can reverse a wave without changing the initial attraction.}
\textbf{a}, Records expire from left to right, starting with the dark block. Crossed lines mark blocks that swap places and reverse their internal order. Percentages give the fraction of 168 piles with net backward motion ($V<0$, \hyperlink{revcheck}{Supplementary Note~5}).
\textbf{b}, Colour shows the transverse mean number of drains per $4\times4$ block in three copies of one pile ($L=128$, $\beta=0.145$). The wave travels along $+x$ before the exchange (dashed lines). Starting from the frame at sweep 512, we measured signed phase motion $V$ over the next 512 sweeps (brackets).
\textbf{c}, Each point represents one pile. Numbers give quadrant counts. In 113 piles (shaded), the wave moved forwards after the middle exchange and backwards after the end exchange.
\textbf{d}, Mode amplitude in \textbf{b}, with symbols as in \textbf{a}. Shading marks the same measurement window.
\textbf{e}, Dashed curves show where attraction fades as records expire. For a rightward-moving band, loss behind favours advance and loss ahead favours braking (schematic).
\par\endgroup

\clearpage
\pdfbookmark[0]{Methods}{mainmethods}
\section*{Methods}
\pdfbookmark[1]{Simulations and observables}{msim}
\subsection*{Simulations and observables}

\paragraph*{Microscopic updates.}
We initialized each site with three grains and zero memory and placed $N$ drains uniformly without replacement. We stabilized each addition before the next update.\cite{dhar} We sampled drains with replacement. Drains holding four grains could not move. We normalized $Q_t$ over all four neighbours and rejected occupied destinations without resampling. Matched copies shared random draws.

\paragraph*{Memory.}
The activity score stays fixed throughout sweep $t$ (Extended Data Fig.~\ref{ed:feedbackmap}). With rectangular memory, the new toppling count $v_t(x)$ replaces the expiring count $u_t(x)$ at the end of each sweep, giving
\begin{equation}
 A_{t+1}(x)-A_t(x)=v_t(x)-u_t(x).
 \label{eq:queue}
\end{equation}
In chronological order $u_t(x)=v_{t-W}(x)$. Reordering can change $u_t$ while preserving $A_t$ (\hyperlink{display5}{Fig.~5a}).

For record age $j\geq1$, the three kernels are
\begin{equation}
 w_j^{\rm box}=\mathbf{1}_{j\leq W},\quad
 w_j^{(1)}=W(1-\alpha)\alpha^{j-1},\quad
 w_j^{(2)}=Wj(1-\gamma)^2\gamma^{j-1},
 \label{eq:weights}
\end{equation}
with $W=256$, $\alpha=255/257$ and $\gamma=255/259$. Each kernel has weight $W$ and mean age 128.5 sweeps (128 in continuous time, \hyperlink{continuum}{Supplementary Note~2}).

\paragraph*{Observation windows.}
For freely evolving bands, time zero marks feedback onset. The memory comparisons (\hyperlink{display1}{Fig.~1} and Extended Data Fig.~\ref{ed:avalanche}a,b,d,e) used 2,048 unbiased sweeps. For Figs.~\hyperlink{display2}{2} and \hyperlink{display4}{4b}, we prepared a separate set of initial states over 4,096 unbiased sweeps. At $L=512$ and $\beta=0.30$, these two figures share the same five initial states. The main window covered sweeps 4,097--8,192 in both series, including the matched unbiased controls in \hyperlink{display2}{Fig.~2c}. Time zero in Extended Data Fig.~\ref{ed:avalanche}g,h represents the final 2,048 unbiased sweeps.

\paragraph*{Local oscillations.}
Every 16 sweeps we recorded the drain count $I_0$ (spatial mean one) and intervening topplings in each $4\times4$ block. For each observable (\hyperlink{display1}{Fig.~1e}), we subtracted each block's temporal mean, pooled overlapping pairs across blocks at each lag without wraparound, divided their inner product by the product of their norms and averaged over piles.

\paragraph*{Density spectra.}
For band spacing (Figs.~\hyperlink{display1}{1f}, \hyperlink{display2}{2a}, \hyperlink{display4}{4b} and Extended Data Table~\ref{ed:spacingtable}), we applied orthonormal spatial Fourier transforms to $I_0-1$ and divided the temporal transform by 128 in each non-overlapping 128-frame window. We summed power over periods of 128--1,024 sweeps and averaged over windows, piles and modes within each shell $\kappa=\operatorname{round}[L|\mathbf k|/(2\pi)]$. The strongest non-zero shell gave the spacing $L/\kappa$ without interpolation.

For \hyperlink{display3}{Fig.~3b}, we divided the spatial transform of $I_0-1$ by the block count and averaged squared moduli over modes per shell and 63 unfiltered full-lattice maps (every 32 sweeps from 4,016 to 6,000). Only the displayed snapshots underwent Gaussian smoothing (standard deviation four sites).

For total oscillatory power (Extended Data Fig.~\ref{ed:avalanche}a,b,d,g), we divided the space--time transform of $I_0-1$ by the product of block and frame counts. We summed squared moduli over all directions and both frequency signs for periods of 200--600 sweeps and wavelengths of 16--48 or 12--96 sites. The main window contained 256 frames and each time-course window 128. Panels d,e used the five $L=512$ initial states from a,b at all 18 feedback strengths.

\paragraph*{Avalanche statistics.}
We counted repeated topplings in $S$ and retained all $m$ additions, including $S=0$.\cite{tebaldi} With total grain content $h$, mean loss was $1+(h^{\rm start}-h^{\rm end})/m$, within $10^{-5}$ of unity at $\beta=0$ and 0.30 (\hyperlink{display2}{Fig.~2c}). For \hyperlink{display2}{Fig.~2b}, we pooled additions across piles and plotted $\Pr(S\ge s)$ where at least 100 additions met the threshold. For avalanches with $S\ge s$, we divided their total toppling count by all topplings to obtain their share, or by $m$ to obtain their contribution to mean size. We averaged both measures and $S_{21}=\langle S^2\rangle/\langle S\rangle$ equally across piles (Extended Data Fig.~\ref{ed:avalanche}c,h). For $s=1{,}024$, the increase in this contribution accounted for 74\% of the increase in mean size (\hyperlink{display2}{Fig.~2c}).
We counted drains in the source block and its eight neighbours ($12\times12$ sites), grouping counts as 0--2, 3--5, \ldots, 12--14 and $\geq15$. We averaged $S$ within bins per pile, then across piles (Extended Data Fig.~\ref{ed:avalanche}i and \hyperlink{localcheck}{Supplementary Note~5}).

\pdfbookmark[1]{Geometric pricing and transport}{mprice}
\subsection*{Geometric pricing and transport}

\paragraph*{Price of a fixed layout.}
For a non-empty layout $n$, the recurrent states form an Abelian group of order $R=\det K_n$.\cite{dhar} This also counts spanning trees when each drain connects to a common sink.\cite{majumdar} Characters over $\mathbb C$ diagonalize the addition tensor $\mathbf1_{c=a+b}$ because $\sum_{a,b}\chi_i(a)\chi_j(b)\overline{\chi_k(a+b)}=R^2\delta_{ik}\delta_{jk}$.\cite{yan} In the asymptotic spectrum of tensors,\cite{strassen} OpenAI's Euclidean pricing rule (theorem 1.1)\cite{openai} prices one bit shared among three points at half the perimeter of their triangle. In these units the $R$ shared labels give $H(n)=\log_2 R$ bits.

\Needspace{8\baselineskip}
\paragraph*{Transport from price changes.}
Write $\mathbf e_x$ for the unit vector at $x$ and $\mathbf e$ for the vector of ones. Adding a unit edge from $x$ to the sink or to $y$ adds $aa^{\mathsf T}$ to $K_n$, with $a=\mathbf e_x$ or $\mathbf e_x-\mathbf e_y$, respectively. Parallel edges are allowed. The determinant lemma gives $2^{\delta H}-1=a^{\mathsf T}G_na$.\cite{baras} Denoting the respective price changes by $\delta_x H$ and $\delta_{xy}H$, we obtain $2^{\delta_xH}-1=G_n(x,x)$ and $2^{\delta_{xy}H}-1=G_n(x,x)+G_n(y,y)-2G_n(x,y)$. Summing over all unordered site pairs, including non-neighbours, gives
\begin{equation}
 C_{\rm fix}(n)=\frac{\mathbf e^{\mathsf T}G_n\mathbf e}{L^2}
 =\sum_x(2^{\delta_x H}-1)-\frac1{L^2}\sum_{x<y}(2^{\delta_{xy}H}-1).
 \label{eq:price-response}
\end{equation}
At stationarity, grain balance for a source at $x$ gives $K_nG_n(\cdot,x)=\mathbf e_x$ for the mean toppling vector. By symmetry $U=G_n\mathbf e$. Summing $K_nU=\mathbf e$ over sites yields $\sum_x n_xU_x=L^2$. Taking the inner product with $U$ gives
\[
 L^2C_{\rm fix}(n)=\sum_{\langle x,y\rangle}(U_x-U_y)^2+\sum_x n_x U_x^2 .
\]
Each bond contributes once because $U_x(U_x-U_y)+U_y(U_y-U_x)=(U_x-U_y)^2$.\cite{tartaglia} The mean of $U_x$ over drains is $L^2/N=1/\rho_0$. Expanding the second sum about this mean cancels the cross term and gives equation~(\ref{eq:fixed}).

\paragraph*{Frozen layouts.}
For \hyperlink{display2}{Fig.~2d--f} we sampled five matched pairs of $L=256$ piles with rectangular memory at $\beta=0$ and 0.30. Each pile supplied 16 layouts, one every 256 sweeps from 4,224 to 8,064. We also randomly permuted each banded layout once. Panels d and e show the 4,096 drains at sweep 8,064 before and after shuffling. We solved $K_nU=\mathbf e$ by preconditioned conjugate gradients (maximum absolute residual below $2.1\times10^{-10}$), averaging first over layouts and then piles. For Extended Data Fig.~\ref{ed:avalanche}i we grouped sites across all 16 snapshots by local drain count at $\beta=0.30$. Within each group we compared mean $U_x$ with mean avalanche size for the same five piles with mobile drains.

\paragraph*{Unbiased motion and screening.}
At $\beta=0$, grain addition permutes recurrent states at fixed $n$. Moving a sink edge preserves the internal neighbour counts in the burning test.\cite{dhar,majumdar} Each hop preserving stability therefore preserves recurrence and has an equally probable reverse. The uniform law on recurrent height--layout pairs is invariant, giving layout $n$ weight $2^{H(n)}$.

To allow $N$ to fluctuate, we assigned each site $x$ a fugacity $e^{\mu_x}$ and set $\theta_x=e^{\mu_x}/(1+e^{\mu_x})$. The determinant is affine in each diagonal entry, so summing over occupations gives
\begin{equation}
 \Xi=\sum_n e^{\sum_x\mu_x n_x}\det K_n
 =\prod_x(1+e^{\mu_x})\det K_\theta,\qquad
 K_\theta=\mathcal L+\operatorname{diag}\theta .
 \label{eq:partition}
\end{equation}
For uniform $\mu$, write $\zeta=e^\mu$, $\Lambda_{\mathbf k}=4-2\cos k_1-2\cos k_2$ and $Z_N=2^{H_N}$. We evaluated equation~(\ref{eq:mean}) from the ratio $Z_{N+1}/Z_N$ of adjacent coefficients of $\Xi=Z(\zeta)=\sum_N Z_N\zeta^N=\prod_{\mathbf k}[\Lambda_{\mathbf k}+(1+\Lambda_{\mathbf k})\zeta]$, rescaling the fugacity to centre the distribution near $N$. The mean Green function differs from $G_\theta=K_\theta^{-1}$ only in the uniform mode. This correction vanishes at fixed positive density in the bulk limit (\hyperlink{static}{Supplementary Notes~1} and \hyperlink{neutral}{2}).

\Needspace{11\baselineskip}
\pdfbookmark[1]{Field theory and numerical evolution}{mfield}
\subsection*{Field theory and numerical evolution}

\paragraph*{Local coefficients.}
At uniform $\theta$, set $g_x=G_\theta(0,x)$ and $c=\theta(1-\theta)$. Differentiating $\ln\Xi$ gives the density $\rho$ and susceptibility $\chi=\mathrm d\rho/\mathrm d\mu$. Counting allowed hops gives the initial mobility $M$. Together these calculations (\hyperlink{static}{Supplementary Note~1}) yield
\begin{equation}
 \begin{aligned}
 \rho&=\theta+cg_0,\qquad \chi=c\,\frac{\mathrm d\rho}{\mathrm d\theta},\\
 M&=\frac{1-p}{4}c\big[(1-\theta g_0)^2-\theta^2g_{e_1}^2\big],
 \qquad g_{e_1}=\frac{(4+\theta)g_0-1}{4}.
 \end{aligned}
 \label{eq:M}
\end{equation}
Here $e_1$ is a lattice unit vector. With $\mu=\ln[\theta/(1-\theta)]$, we have $\theta'=c/\chi$, $\mu'=1/\chi$ and $D=M/\chi$. At $\rho_0=1/16$, $\theta=0.0415350$, $\chi=0.0559246$, $M=0.00833041$ and $D\simeq0.1490$.

For $f_x=\beta A_t(x)$ and $B_x=\sum_{y\sim x}e^{f_y}$, the proposal rule gives $e^{f_x}B_xQ_t(x,y)=e^{f_x+f_y}$ on allowed bonds. To first order the change in $\ln(e^{f_x}B_x)$ is $f_x$ plus its neighbour average, approaching $2\beta A_t(x)$ at long wavelengths.\cite{othmer} This gives the potential $\mu-2\beta A$ in equation~(\ref{eq:pde-density}). We use the unbiased coefficients at the local density, neglecting transient grain storage and temporal correlations in the hopping current.

\paragraph*{Linear response.}
In the uniform steady state the potential gradient vanishes, so variations in $M$ drop out to first order. Linearizing about $(\rho_0,v_0)$ gives
\[
 (-\nabla^2+\theta)\,\delta v=-v_0\theta'\,\delta\rho,\qquad
 \partial_t\delta\rho=M\nabla^2(\mu'\delta\rho-2\beta\,\delta A).
\]
For $q=|\mathbf k|>0$, write $z=\delta\rho_{\mathbf k}$ and $m=\delta A_{\mathbf k}$. The continuum counterpart of $U$ is $v/j_0$. By equation~(\ref{eq:feedback}), the contribution of this mode to the squared net flow is
\[
 q^2(r/j_0)^2|z|^2
 =\left(\frac{1-\theta}{\chi}\right)^2\frac{q^2|z|^2}{(\theta+q^2)^2}.
\]
At fixed $|z|$, normalizing by the maximum at $q^2=\theta$ gives $4\theta q^2/(\theta+q^2)^2$ (\hyperlink{display4}{Fig.~4a}). The density mode obeys
\[
 \dot z=-dz+bm,\qquad d=Dq^2,\qquad b=2\beta Mq^2 .
\]
For $z\propto e^{st}$, equation~(\ref{eq:pde-memory}) gives $m=-r(q)\widehat w(s)z$ with $\widehat w(s)=\int_0^\infty w(\tau)e^{-s\tau}\,\mathrm d\tau$, yielding equation~(\ref{eq:kernel}). The uniform mode is conserved.

\paragraph*{Dispersion with one score update per sweep.}
To match the microscopic timing, we hold $m_t$ fixed during sweep $t$. At elapsed time $0\le a\le1$ the density mode is $z(a)=e^{-da}z_t+b(1-e^{-da})m_t/d$. Its final value gives $z_{t+1}$, and integrating $-r(q)z(a)$ gives the new activity record. With $E=e^{-d}$ and $\ell=(1-E)/d$,
\begin{equation}
 z_{t+1}=Ez_t+b\ell m_t,\qquad
 v_{\mathbf k,t}=-r(q)\left[\ell z_t+\frac{b(1-\ell)}{d}m_t\right].
 \label{eq:step}
\end{equation}
For a multiplier $\eta=e^s$ per sweep, $m_t=\sum_{j\ge1}w_jv_{\mathbf k,t-j}=\widehat w_{\rm sw}(s)v_{\mathbf k,t}$. Eliminating $z_t$ gives
\begin{equation}
 \eta-E+b\,r(q)\widehat w_{\rm sw}(s)
 \left[\ell^2+(\eta-E)\frac{1-\ell}{d}\right]=0,\qquad
 \widehat w_{\rm sw}(s)=\sum_{j\ge1}w_j\eta^{-j}.
 \label{eq:pole}
\end{equation}
\par\Needspace{5\baselineskip}
For rectangular memory we selected the principal oscillatory root with positive frequency (\hyperlink{continuum}{Supplementary Note~2}). At the prescribed wavelengths we checked that $\eta$ matched the leading eigenvalue of the one-sweep map in the upper half-plane. For the dotted curve in \hyperlink{display4}{Fig.~4b} we maximized $\operatorname{Re}s$ on this branch over $0.10\le q\le0.31$. At the four sampled strengths $\beta\le0.120$ the maximum is negative, identifying the least damped oscillation.

\paragraph*{Free evolution of the field.}
The sandpile supplied nine initial density maps 32 sweeps apart. In \hyperlink{display3}{Fig.~3} they spanned sweeps $-240$ to $+16$ (one pile per feedback strength after 2,048 unbiased sweeps). In \hyperlink{display4}{Fig.~4b} they spanned $-256$ to 0 (five piles). We smoothed each map with a periodic Gaussian of standard deviation 2.8 sites, subdivided each block into four cells of side two, solved equation~(\ref{eq:pde-activity}) and interpolated the resulting rates linearly in time. From the final map onwards, the field evolved under equation~(\ref{eq:pde}) with no further input from the pile or added noise.

Finite-volume fluxes used arithmetic face averages of $D$ and harmonic averages of $M$. We integrated the rectangular memory by the trapezoidal rule and advanced density by second-order Adams--Bashforth after an Euler start. We chose the integration step independently of the microscopic update interval in equation~(\ref{eq:step}). We used one sweep per step in \hyperlink{display3}{Fig.~3} and \hyperlink{display4}{Fig.~4b}, reducing it to half a sweep for $\beta\geq0.25$ in \hyperlink{display4}{Fig.~4b}.

For \hyperlink{display4}{Fig.~4b} we evolved the nonlinear field and its linearization for 8,192 sweeps from identical histories on the same grid. We averaged both fields over $4\times4$ blocks and measured spacing as in the pile. At $\beta=0.080$ both main-window spectra peaked at the system size. We therefore averaged $|\lambda_{\rm field}/\lambda_{\rm pile}-1|$ over the 17 strengths with interior peaks (\hyperlink{fieldcheck}{Supplementary Note~5}). The 11.4\% error refers to the finite-time spectrum of the linearized field (not plotted). The dotted curve shows the wavelength selected by the dispersion relation.

\pdfbookmark[1]{Wave experiments and statistics}{mrev}
\subsection*{Wave experiments and statistics}

\paragraph*{Release of prepared waves.}
After 1,024 unbiased sweeps we multiplied the proposal weight at $y$ by $\exp[0.25\cos(qy_1-2\pi t/352)]$ for 1,024 sweeps at $\beta=0$. On release, we removed the bias, activated feedback with rectangular memory and sampled $Z_a(t)=(2/N)\sum_x n_x(t)e^{-\mathrm{i} qx_1}$ every 16 sweeps. For $n_p$ independent preparations indexed by $a$, averaging cross-products over distinct pairs gives an unbiased estimate of $|\mathbb E Z_a(t)|^2$,
\begin{equation}
 \mathcal P(t)=
 \frac{\big|\sum_a Z_a(t)\big|^2-\sum_a|Z_a(t)|^2}{n_p(n_p-1)} .
 \label{eq:release}
\end{equation}
We averaged $\mathcal P$ over sweeps $[256,656)$ and $[896,1296)$ after release. The coherent amplitude growth rate was $\ln(\overline{\mathcal P}_2/\overline{\mathcal P}_1)/(2\times640)$ per sweep, with window centres 640 sweeps apart. Phase dispersion across piles can reduce this rate. We obtained $T$ by dividing $2\pi$ by the absolute slope fitted to the unwrapped phase of the ensemble mean over $[256,1296)$.

\Needspace{8\baselineskip}
At $L=128$, we tested five wavelengths ($q=2\pi\kappa/L$, $\kappa=2,\ldots,6$) at nine feedback strengths and nine additional strengths at a wavelength of 32 sites. Reusing preparations across strengths within each wavelength gave 24,192 continuations from 8,704 independent preparations. For $\kappa=3,\ldots,6$, we used 128 independent preparations per condition. To resolve the phase of the longest wave ($\kappa=2$), we used 8,192 preparations at $\beta=0.100$, 3,072 at 0.125 and 1,024 at each of the other seven strengths. We retained all runs and calculated the relative period error for each of the 54 conditions as $|T_{\rm theory}/T_{\rm measured}-1|$.

Independent size tests used the same 32-site preparation protocol and analysis windows (Extended Data Fig.~\ref{ed:avalanche}f and \hyperlink{releasecheck}{Supplementary Note~5}). At each feedback strength ($\beta=0.125$ and 0.145), we used 768, 160, 32 and 12 independent preparations at $L=64$, 128, 256 and 512, respectively.

\Needspace{9\baselineskip}
\paragraph*{Memory reordering.}
For \hyperlink{display5}{Fig.~5}, we ran 2,048 unbiased sweeps, then applied feedback with rectangular memory ($\beta=0.145$) for 163,840 sweeps at $L=128$ or 131,072 at larger sizes. We recorded another 2,048 sweeps before making three copies of each pile. Numbering records from oldest to newest, we exchanged positions $i$ and $257-i$ for $i=1,\ldots,64$ (ends) or $65,\ldots,128$ (middle).

Let $z_{\mathbf k}(t)$ be the spatial mean of $I_0(\mathbf x,t)e^{\mathrm{i}\mathbf k\cdot\mathbf x}$. We measured signed phase motion by
\begin{equation}
 D_t=\overline{z_{\mathbf k}(t)}z_{\mathbf k}(t+16),\qquad
 V=\frac{\sum_t\operatorname{Im} D_t}{\sum_t |D_t|}.
 \label{eq:V}
\end{equation}
Among wavelengths of 16--64 sites, we selected the mode maximizing $|\sum_t\operatorname{Im} D_t|$ over the preceding 1,024 sweeps and oriented $\mathbf k$ for positive $V$. With $\mathbf k$ fixed, we used the frame at sweep 512 after exchange as the starting point and computed $V$ over the next 512 sweeps (32 increments of 16 sweeps each). Negative $V$ indicates net backward motion (\hyperlink{revcheck}{Supplementary Note~5}). Figure~\hyperlink{display5}{5b} shows the axial example with the largest prior root-mean-square amplitude at $L=128$.

\paragraph*{Statistics.}
We resampled independent piles, preserving paired conditions and times. Pointwise 95\% bootstrap percentile intervals\cite{efron} used 5,000 draws for release experiments and 20,000 draws stratified by size for \hyperlink{display5}{Fig.~5a}. In equation~(\ref{eq:release}), we weighted pairs by resampling multiplicity and excluded pairs from the same preparation.

\Needspace{5\baselineskip}
\singlespacing
\pdfbookmark[1]{Disclosures and availability}{declarations}

\paragraph*{Use of artificial intelligence.}
Q.Y. used OpenAI Codex (GPT-6) to explore hypotheses, develop derivations, search the literature, analyse results and draft and revise substantial portions of the manuscript. Codex also assisted with simulation, analysis, visualization and formal verification code. Key derivations were verified in Lean, and numerical results were checked for reproducibility. Q.Y. directed the research, interpreted the findings and takes full responsibility for the work.

\paragraph*{Data availability.}
The simulation data and numerical results underlying this study will be publicly available upon publication on \href{https://github.com/YanQH-Gausoul/adaptive-sandpile/tree/24fee3b15914b01a9a72f6e6c295af3812a4c38a}{GitHub}.\cite{sandpilecode} The archive includes the measurements needed to reproduce the numerical analyses, figures, tables and Supplementary Videos. During peer review, the data are available to editors and reviewers on request.

\paragraph*{Code availability.}
The simulation, analysis, visualization and formal verification code will be publicly available upon publication on \href{https://github.com/YanQH-Gausoul/adaptive-sandpile/tree/24fee3b15914b01a9a72f6e6c295af3812a4c38a}{GitHub}.\cite{sandpilecode} The computational workflow supports both complete simulations from random seeds and reproduction of the numerical results from archived measurements. Supplementary Code~1 contains the Lean source files, a theorem index and verification instructions. The scope of the formal verification is described in \hyperlink{proofcheck}{Supplementary Note~5}. During peer review, the code is available to editors and reviewers on request.

\Needspace{9\baselineskip}
\begingroup
\small\setstretch{1.12}
\renewcommand{\refname}{Methods references}
\pdfbookmark[0]{Methods references}{methodsrefs}

\endgroup

\pdfbookmark[0]{Author information}{authorinfo}
\paragraph*{Acknowledgements.}
Q.Y. thanks Cong Meng for discussions.

\paragraph*{Funding.}
This work was supported by the Natural Science Foundation of Shanghai (Key Support Project No.~26ZC1405000) and the National Natural Science Foundation of China (Grant No.~12575231).

\paragraph*{Author contributions.}
Q.Y. conceived the study, guided the development of the model and the design of the numerical experiments, interpreted the results and shaped the main argument of the manuscript. Q.Y. selected the results to present, wrote parts of the manuscript and revised the text and figures.

\paragraph*{Competing interests.}
Q.Y. holds a part-time position at Sunup Fusion.

\paragraph*{Additional information.}
Supplementary Information contains five Supplementary Notes. The two Supplementary Videos and Supplementary Code~1 will be available on GitHub upon publication.\cite{sandpilecode} Correspondence and requests for materials should be addressed to Qinghao Yan.

\clearpage
\begingroup
\setstretch{1.12}
\pdfbookmark[0]{Extended Data}{extendeddata}
\newcounter{edfigure}
\newcounter{edtable}
\newcommand{\edstart}[2]{%
  \refstepcounter{edfigure}\label{ed:#1}%
  \pdfbookmark[1]{Extended Data Fig. \theedfigure. #2}{bookmark-ed-#1}}
  \edstart{avalanche}{Band dynamics and avalanche transport across system sizes and memory kernels}%
  {\noindent\makebox[\linewidth][c]{\includegraphics[width=170mm,height=150mm,keepaspectratio]{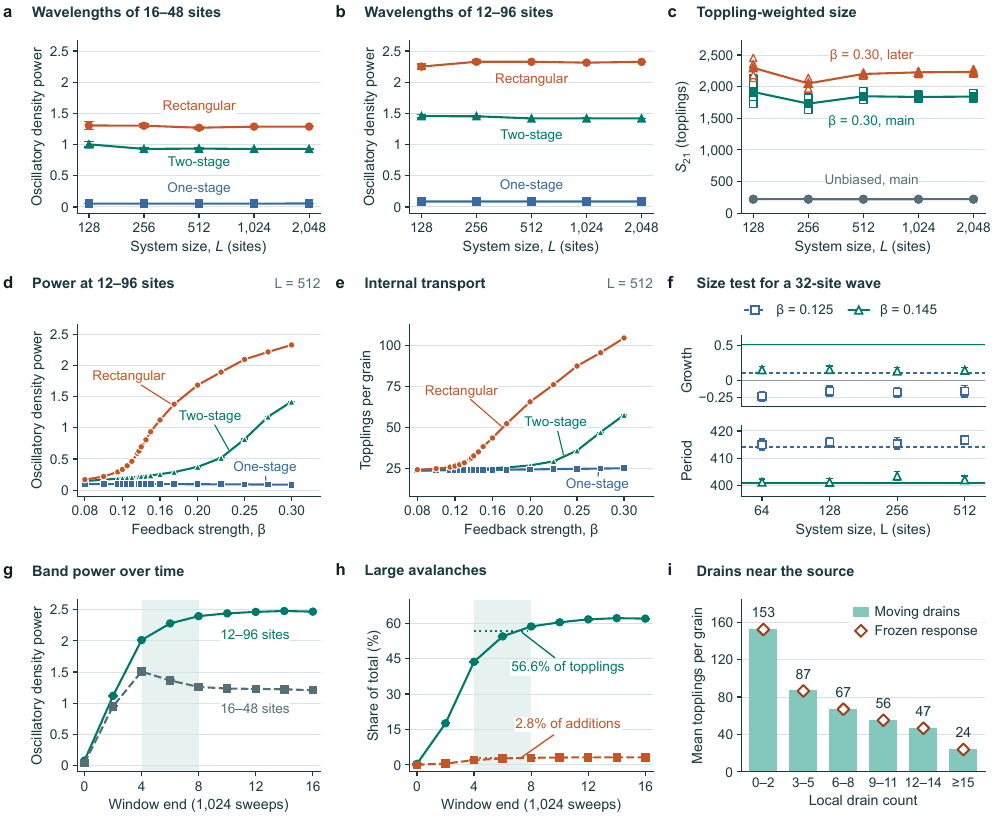}}\par}\medskip
  \noindent\textbf{Extended Data Fig.~\theedfigure\ \textbar\ Band dynamics and avalanche transport across system sizes and memory kernels.}\enspace\ignorespaces
\textbf{a}, \textbf{b}, Drain density power at wavelengths of 16--48 and 12--96 sites for the three kernels in \hyperlink{display1}{Fig.~1b} with matched initial states.
\textbf{c}, Toppling-weighted avalanche size $S_{21}=\langle S^2\rangle/\langle S\rangle$. Open and filled symbols show individual piles and means. Both windows use the same strong-feedback piles (later window, sweeps 8,193--16,384).
\textbf{d}, \textbf{e}, Power as in \textbf{b} and mean topplings per grain versus feedback strength ($L=512$).
\textbf{f}, Growth per 1,000 sweeps and period in sweeps after releasing a 32-site wave. Each feedback strength uses 768, 160, 32 and 12 independent preparations at $L=64$, 128, 256 and 512, respectively. Lines show linear predictions, symbols show simulations and bars give pointwise 95\% bootstrap intervals.
\textbf{g}, \textbf{h}, Power in both wavelength bands and contributions of large avalanches in 2,048-sweep windows ($L=1{,}024$). In the shaded main window (sweeps 4,097--8,192), 2.8\% of additions triggered avalanches with $S\geq1{,}024$. These avalanches accounted for 56.6\% of all topplings. Dotted lines in \textbf{h} mark both percentages.
\textbf{i}, Mean topplings per grain by local drain count ($12\times12$ sites, $L=256$) for moving drains (bars) and frozen layouts (diamonds, 16 per pile).
Except in \textbf{f}, each condition uses five piles and error bars denote s.e.m. Power integrates periods of 200--600 sweeps. Panels \textbf{a}, \textbf{b}, \textbf{d}, \textbf{e} and \textbf{i} use the main window. Unless indicated, $\beta=0.30$ with rectangular memory.

\clearpage
\begingroup
\setstretch{1.10}
\definecolor{ink}{HTML}{134759}
\definecolor{mapblue}{HTML}{205575}
\definecolor{mapgreen}{HTML}{11695F}
\definecolor{maprust}{HTML}{994620}
\definecolor{mapline}{HTML}{4B6774}
\tikzset{
  panel/.style={rounded corners=1.5mm,align=center,inner sep=1.2mm,
    font=\sffamily\fontsize{9.5}{11.4}\selectfont,minimum height=15mm,
    minimum width=73mm,line width=.5pt,draw=mapblue!55,fill=mapblue!5},
  active/.style={panel,draw=mapgreen!65,fill=mapgreen!5},
  result/.style={panel,draw=maprust!65,fill=maprust!5},
  link/.style={-{Stealth[length=2.0mm,width=1.7mm]},draw=mapline,line width=.73pt},
  branch/.style={draw=mapline,line width=.73pt},
  smalltitle/.style={font=\sffamily\bfseries\footnotesize,text=mapline}
}
\edstart{theorymap}{From geometric price to transport and scale selection}
{\noindent\makebox[\linewidth][c]{%
\begin{tikzpicture}[x=1mm,y=-1mm]
\node[panel,minimum width=97mm,fill=ink,draw=ink,text=white] (price) at (0,0)
  {\textbf{Recurrent states of the microscopic pile}\\
   Geometric price\quad $H(n)=\log_2\det K_n$};
\node[panel] (fixed) at (-41,24)
  {\textcolor{mapblue}{\textbf{Fixed drains}}\\
   Edge price changes give $G_n$ and $U=G_n\mathbf e$};
\node[panel] (free) at (41,24)
  {\textcolor{mapblue}{\textbf{Unbiased motion}}\quad (\ref{eq:mean})\\
   $\mathbb E_N S=1+2^{H_{N+1}-H_N}$};
\draw[branch] (price.south) -- (0,12);
\draw[link] (0,12) -| (fixed.north);
\draw[link] (0,12) -| (free.north);
\node[panel] (flux) at (-41,46)
  {\textcolor{mapblue}{\textbf{Transport balance}}\quad (\ref{eq:fixed})\\
   Net flow $U_x-U_y$ and unequal drain loads\\
   raise $C_{\rm fix}$ above $1/\rho_0$};
\node[panel] (screen) at (41,46)
  {\textcolor{mapblue}{\textbf{Bulk screening}}\quad (\ref{eq:screening-length})\\
   $\bar G(q)\simeq(\theta+q^2)^{-1}$\\
   $\xi=\sqrt{\bar S_0}\simeq4.91$ sites};
\draw[link] (fixed) -- (flux);
\draw[link] (free) -- (screen);
\node[active] (field) at (41,69)
  {\textcolor{mapgreen}{\textbf{Conserved field model}}\quad (\ref{eq:pde})\\
   Use local equilibrium coefficients\\
   and add motion with memory};
\node[active] (resp) at (-41,69)
  {\textcolor{mapgreen}{\textbf{Linear spatial response}}\quad (\ref{eq:feedback})\\
   $\delta v_{\mathbf k}=-r(q)\,\delta\rho_{\mathbf k}$\\
   Net flow is proportional to $-\nabla(v/j_0)$};
\draw[link] (screen) -- (field);
\draw[link] (field) -- (resp);
\draw[link,dashed] (flux) -- (resp);
\node[result,minimum height=20mm] (static) at (-41,98)
  {\textcolor{maprust}{\textbf{Fixed density contrast}}\\
   Squared net flow peaks at $q=\sqrt{\theta}$\\
   $\lambda_{\rm peak}=2\pi\xi\simeq30.8$ sites};
\node[result,minimum height=20mm] (dyn) at (41,98)
  {\textcolor{maprust}{\textbf{Modes with feedback}}\quad (\ref{eq:kernel})\\
   Spatial response and memory give $s=\sigma+\mathrm i\omega$\\
   Wavelength, period and growth rate};
\draw[link] (resp) -- (static);
\draw[link] (field) -- (dyn);
\draw[link] (-41,82) -| (21,88);
\end{tikzpicture}}\par}\medskip
\noindent\textbf{Extended Data Fig.~\theedfigure\ \textbar\ From geometric price to transport and scale selection.}\enspace Equations~(\ref{eq:fixed}) and (\ref{eq:mean}) are exact. Equation~(\ref{eq:screening-length}) gives the long-wavelength bulk response. The dashed arrow links lattice and continuum flows. At fixed density contrast, the flow peak is independent of memory. The fastest-growing wavelength depends on memory.\par
\clearpage
\edstart{feedbackmap}{How activity attracts its own dissipation}
{\noindent\makebox[\linewidth][c]{%
\begin{tikzpicture}[x=1mm,y=-1mm]
\node[panel,minimum width=44mm] (activity) at (-55,0)
  {\textcolor{mapblue}{\textbf{Activity rises}}\\More topplings, $v\uparrow$};
\node[active,minimum width=44mm] (memory) at (0,0)
  {\textcolor{mapgreen}{\textbf{Records accumulate}}\\Score $A$ rises with a lag};
\node[result,minimum width=44mm] (move) at (55,0)
  {\textcolor{maprust}{\textbf{Drains move in}}\\Local density $\rho\uparrow$};
\draw[link] (activity) -- (memory);
\draw[link] (memory) -- (move);
\draw[link,draw=maprust] (move.south) -- (55,17) -- (-55,17) -- (activity.south);
\node[fill=white,text=maprust,font=\sffamily\small] at (0,17)
  {Stronger local dissipation suppresses activity};
\node[smalltitle] at (0,28) {One sweep of the microscopic pile};
\node[panel,minimum width=49mm] (events) at (-53,41)
  {\textbf{Sweep $t$}\quad $N$ updates\\Use $A_t$ for every proposal};
\node[active,minimum width=45mm] (tally) at (0,41)
  {\textbf{End of sweep}\\Update the score using $v_t$};
\node[result,minimum width=49mm] (next) at (53,41)
  {\textbf{Sweep $t+1$}\\Use the updated score $A_{t+1}$};
\draw[link] (events) -- (tally);
\draw[link] (tally) -- (next);
\end{tikzpicture}}\par}\medskip
\noindent\textbf{Extended Data Fig.~\theedfigure\ \textbar\ How activity attracts its own dissipation.}\enspace Within a sweep, heights and drain positions can change while the score stays fixed (equation~(\ref{eq:queue})). Earlier topplings can attract drains even after a hotspot fades.\par
\clearpage
\endgroup

  \edstart{relay}{Local bursts can reverse travelling bands}%
  {\noindent\makebox[\linewidth][c]{\includegraphics[width=173mm,height=150mm,keepaspectratio]{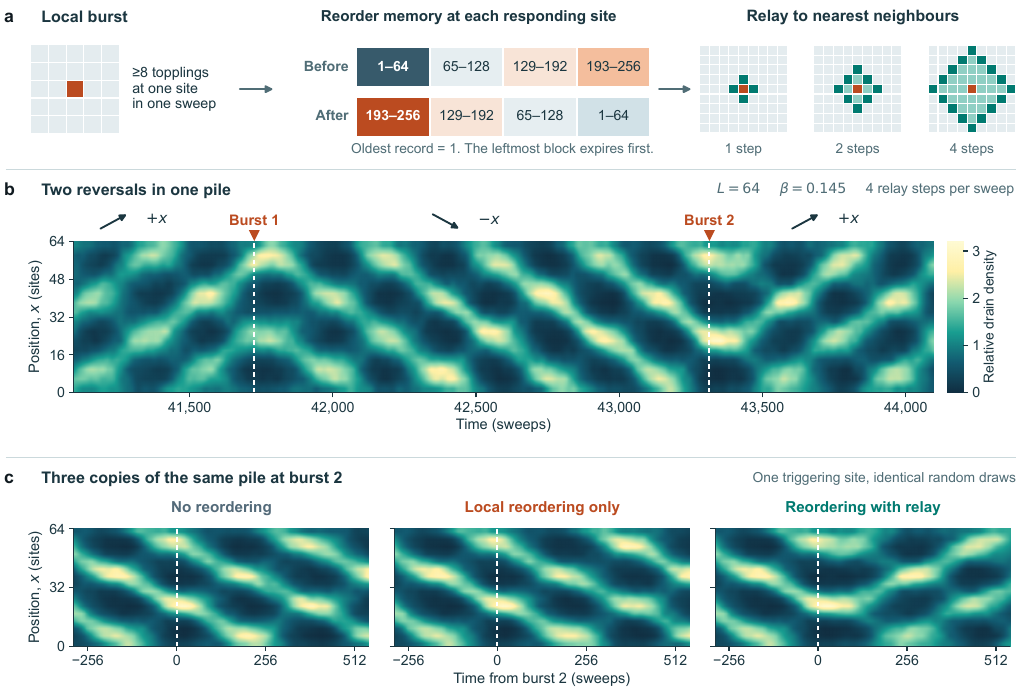}}\par}\medskip
  \noindent\textbf{Extended Data Fig.~\theedfigure\ \textbar\ Local bursts can reverse travelling bands.}\enspace\ignorespaces
\textbf{a}, A burst of topplings (orange) triggers memory reordering. Sites at the advancing front (dark green) relay the signal to their neighbours. Light green marks sites already reached.
\textbf{b}, Two reversals in one pile (Supplementary Video~2). In \textbf{b} and \textbf{c}, colour shows relative drain density averaged along $y$. Dashed lines mark the bursts.
\textbf{c}, Three copies of the pile at the second burst, when a single site reached the threshold. In this example, the bands reversed only when sites relayed the signal (\hyperlink{relay}{Supplementary Note~4}).
\clearpage
\refstepcounter{edtable}\label{ed:spacingtable}
\pdfbookmark[1]{Extended Data Table \theedtable. Band spacing by memory kernel and observation window}{bookmark-ed-spacingtable}
\noindent\textbf{Extended Data Table~\theedtable\ \textbar\ Band spacing by memory kernel and observation window.}\par
\medskip
{\centering\small\sffamily
\renewcommand{\arraystretch}{1.18}
\setlength{\tabcolsep}{3pt}
\begin{tabular*}{\linewidth}{@{\extracolsep{\fill}}lrrrrrrr@{}}
\hline
 & & \multicolumn{2}{c}{1--2,048} & \multicolumn{2}{c}{4,097--8,192} & \multicolumn{2}{c}{Both late intervals}\\
\cline{3-4}\cline{5-6}\cline{7-8}
Memory & Linear & Pile & Field & Pile & Field & Pile & Field\\
\hline
Rectangular & 35.6 & 36.6 & 42.7 & 56.9 & 64.0 & 64.0 & 73.1\\
Two-stage & 30.9 & 36.6 & 39.4 & 46.5 & 56.9 & 51.2 & 64.0\\
One-stage & --- & --- & --- & --- & --- & --- & ---\\
\hline
\end{tabular*}\par}
\smallskip
\noindent Spacings are in lattice sites and times in sweeps after feedback onset ($L=512$, $\beta=0.30$). Pile and Field denote the sandpile and nonlinear field, respectively. Linear predictions maximize growth in equation~(\ref{eq:pole}) over $0.10\le q\le0.31$. Spectra were averaged over consecutive 2,048-sweep windows and five matched histories independent of those in \hyperlink{display4}{Fig.~4b} (\hyperlink{spacing}{Supplementary Note~5}). The first two intervals span one and two windows, respectively. The last columns give identical peaks measured separately over sweeps 8,193--32,768 (12 windows) and 32,769--65,536 (16 windows). Dashes indicate no growing linear mode or no distinct peak.
\clearpage
\endgroup

\clearpage
\begingroup
\setstretch{1.12}
\setlength{\abovedisplayskip}{6pt plus 2pt minus 1pt}
\setlength{\belowdisplayskip}{6pt plus 2pt minus 1pt}
\setcounter{equation}{0}
\renewcommand{\theequation}{S\arabic{equation}}
\renewcommand{\theHequation}{supp.\arabic{equation}}
\pdfbookmark[0]{Supplementary Information}{supplement}
\section*{Supplementary Information}

\Needspace{6\baselineskip}
\pdfbookmark[1]{Note 1. From layout weights to transport and mobility}{bookmarkstatic}
\hypertarget{static}{}
\subsection*{Supplementary Note 1\enspace From layout weights to transport and mobility}

\paragraph*{Mean avalanche size at fixed drain number.}
Let $Z_N=2^{H_N}$ be the total weight of layouts with $|n|=\sum_i n_i=N$. Uniform driving gives $U_i/L^2$ topplings at $i$ and one dissipative toppling overall per grain. For $1\le N<L^2$, mark an ordinary site $i$ and add a drain there. With $n'=n+\mathbf e_i$ and $U'=G_{n'}\mathbf e$, grain balance gives $K_n(U-U')=\mathbf e_iU'_i$. Solving at $i$ and applying the determinant lemma gives
\[
 \frac{U_i}{U'_i}=1+G_n(i,i)=2^{H(n')-H(n)},\qquad
 2^{H(n)}U_i=2^{H(n')}U'_i .
\]
The increase in weight offsets the decrease in activity. Removing the marked drain reverses the pairing. Summing with $\sum_i n'_iU'_i=L^2$ gives
\[
 \sum_{|n|=N}2^{H(n)}\sum_{i:\,n_i=0}U_i
 =\sum_{|n'|=N+1}2^{H(n')}\sum_{i:\,n'_i=1}U'_i=L^2 Z_{N+1}.
\]
Dividing by $L^2Z_N$ gives $Z_{N+1}/Z_N$ ordinary topplings per grain, proving equation~(\ref{eq:mean}). The pairing holds for any source $x$ because the cofactor $2^{H(n)}G_n(i,x)$ omits column $i$. The same ratio arises in hitting times for random spanning forests.\cite{avena}

\paragraph*{Fluctuating drain number.}
At uniform fugacity $\zeta$, multiply equation~(\ref{eq:mean}) by $Z_N\zeta^N$ and sum over $N$. With $Z_0=Z_{L^2+1}=0$, the sum over $Z_{N+1}$ omits $Z_1$, giving
\begin{equation}
 \sum_{N\ge1} Z_N\zeta^N\,\mathbb E_N S
 =\frac{1+\zeta}{\zeta}Z(\zeta)-Z_1 .
 \label{eq:meangen}
\end{equation}
Cofactors are affine in each occupation variable. Summing them as in equation~(\ref{eq:partition}) includes the empty layout, whose determinant vanishes but whose adjugate survives. Subtracting it gives
\begin{equation}
 \langle G_n\rangle_\mu=G_\theta
       -\frac{\operatorname{adj}\mathcal L}{\Xi},\qquad G_\theta=K_\theta^{-1}.
 \label{eq:screen}
\end{equation}
With $u=\mathbf e/L$ and $Z_1=\prod_{\Lambda_{\mathbf k}>0}\Lambda_{\mathbf k}$, we have $\operatorname{adj}\mathcal L=Z_1uu^{\mathsf T}$. Thus only the uniform mode changes. Projecting equation~(\ref{eq:screen}) onto $u$ and multiplying by $\Xi$ recovers equation~(\ref{eq:meangen}) at uniform fugacity.

\paragraph*{Susceptibility.}
Differentiating $\ln\Xi$ with respect to $\mu_i$ gives $\rho_i=\theta_i+\theta_i(1-\theta_i)G_\theta(i,i)$. For uniform $\theta$,
\begin{equation}
 g_0=L^{-2}\sum_{\mathbf k}\frac1{\Lambda_{\mathbf k}+\theta},\qquad
 \chi=c[1+(1-2\theta)g_0+cg'_0],\quad c=\theta(1-\theta).
 \label{eq:chi}
\end{equation}
Here $g'_0=\mathrm dg_0/\mathrm d\theta$. The susceptibility $\chi=\mathrm{Var}_\mu(N)/L^2$ supplies the local response to non-uniform perturbations in the fixed-$N$ field model.

\paragraph*{Mobility.}
A drain can hop from $i$ to a vacant neighbour $j$ if $i$ holds at most three grains. Removing that drain preserves the burning inequalities and pairs allowed hops with states having both sites vacant. Setting both fugacities to zero in equation~(\ref{eq:partition}) and dividing by $\Xi$ gives the joint vacancy probability. With $B=(\mathbf e_i,\mathbf e_j)$,
\begin{equation}
 p_{00}=(1-\theta)^2\det(I_2-\theta B^{\mathsf T}G_\theta B)
 =(1-\theta)^2[(1-\theta g_0)^2-\theta^2 g_{e_1}^2].
 \label{eq:s-empty}
\end{equation}
Restoring the drain at $i$ multiplies the weight by $\zeta$. Including the directed attempt rate gives $M=(1-p)\zeta p_{00}/4$. The origin row of $K_\theta G_\theta=I$ yields $g_{e_1}$ in equation~(\ref{eq:M}).

\clearpage
\Needspace{6\baselineskip}
\pdfbookmark[1]{Note 2. Scale selection and oscillatory instability}{bookmarkneutral}
\hypertarget{neutral}{}
\subsection*{Supplementary Note 2\enspace Scale selection and oscillatory instability}

\paragraph*{Bulk screening.}
To bound the uniform-mode correction in equation~(\ref{eq:screen}), write $\langle N\rangle_\mu=\zeta\,\partial_\zeta\ln Z=\sum_{\mathbf k}p_{\mathbf k}$, where $p_{\mathbf k}=(1+\Lambda_{\mathbf k})\zeta/[\Lambda_{\mathbf k}+(1+\Lambda_{\mathbf k})\zeta]$. Since $p_{\mathbf0}=1$, equation~(\ref{eq:meangen}) gives
\[
 1-\theta\langle S\rangle_\mu=(1-\theta)\Pr_\mu(N=1)
 =(1-\theta)\prod_{\mathbf k\ne0}(1-p_{\mathbf k})
 \leq e^{1-\langle N\rangle_\mu}.
\]
This bound vanishes as $L$ grows at fixed positive mean density. For non-uniform modes, $\Lambda_{\mathbf k}\simeq q^2$ at long wavelengths, giving equation~(\ref{eq:screening-length}).

\hypertarget{chicheck}{}\paragraph*{Spatial response.}
Differentiating $K_\theta G_\theta=I$ gives $\delta G_\theta=-G_\theta\operatorname{diag}(\delta\theta)G_\theta$. Inserting this variation into the density in \hyperlink{static}{Supplementary Note~1} gives
\[
 \chi(\mathbf k)-\chi(\mathbf 0)=
 c^2\sum_x g_x^2[1-\cos(\mathbf k\cdot x)]\geq0 .
\]
Figure~\hyperlink{display4}{4} uses $\chi=\chi(\mathbf 0)$. At $\beta=0.145$ for a 32-site axial wave, substituting $\chi(\mathbf k)$ in $D=M/\chi$ and $\theta'=c/\chi$ alone shifted the predicted period from 400.77 to 401.46 sweeps, within the measured 95\% bootstrap interval of 399.72--403.22 sweeps.

\par\Needspace{7\baselineskip}
\hypertarget{continuum}{}%
\paragraph*{Oscillatory onset.}
For a non-uniform mode let $d=Dq^2$, $b=2\beta Mq^2$ and $r=r(q)$. At neutral stability $s=\mathrm{i}\omega$, equation~(\ref{eq:kernel}) requires
\begin{equation}
 d+br\operatorname{Re}\widehat w(\mathrm{i}\omega)=0,\qquad
 \omega+br\operatorname{Im}\widehat w(\mathrm{i}\omega)=0 .
 \label{eq:s-neutral}
\end{equation}
Delayed attraction must balance diffusion, requiring $\operatorname{Re}\widehat w(\mathrm{i}\omega)<0$. For total weight $W$ and mean age $\tau=W/2$ the continuous kernels give
\[
 \widehat w_{\rm box}=\frac{1-e^{-sW}}s,\qquad
 \widehat w_1=\frac W{1+s\tau},\qquad
 \widehat w_2=\frac W{(1+s\tau/2)^2}.
\]
For $\omega>0$, the first negative interval for rectangular memory is $\pi<\omega W<2\pi$. Two stages give a negative real part for $\omega\tau/2>1$. With one stage it stays positive, and both roots of $\tau s^2+(1+d\tau)s+d+brW=0$ have negative real parts.

On the first rectangular branch put $x=\omega W$. Equation~(\ref{eq:s-neutral}) yields
\[
 dW=-x\cot(x/2),\qquad
 \beta W=-\frac{x}{\sin x}\frac{\theta+q^2}{2j_0(1-\theta)}.
\]
The required feedback diverges as $q\to0$ or $q\to\infty$. It is therefore smallest at a finite wavelength, which need not maximize the squared flow in \hyperlink{display4}{Fig.~4a}.

\paragraph*{Once-per-sweep updates.}
The mean record age is $(W+1)/2=1/(1-\alpha)=(1+\gamma)/(1-\gamma)=128.5$ sweeps. Summing equation~(\ref{eq:weights}) with weights $\eta^{-j}$ gives the transforms in equation~(\ref{eq:pole}),
\[
 \widehat w_{\rm sw}^{\rm box}=\frac{1-\eta^{-W}}{\eta-1},\qquad
 \widehat w_{\rm sw}^{(1)}=\frac{W(1-\alpha)}{\eta-\alpha},\qquad
 \widehat w_{\rm sw}^{(2)}=\frac{W(1-\gamma)^2\eta}{(\eta-\gamma)^2}.
\]
The first expression tends to $W$ at $\eta=1$. The exponential filters also follow from recursions valid beyond the convergence regions of the series.

\Needspace{9\baselineskip}
\paragraph*{Continuous field evolution.}
The continuous mean age is 128 sweeps. For one stage we used $A=Wa_1$ with $\tau\dot a_1=v-a_1$. For two stages we used $A=Wa_2$ with
\[
  (\tau/2)\dot a_1=v-a_1,\qquad (\tau/2)\dot a_2=a_1-a_2 .
\]
We integrated the filters exactly for piecewise linear $v$.

\par\Needspace{10\baselineskip}
\pdfbookmark[1]{Note 3. How forgetting redirects a travelling mode}{bookmarksweep}
\hypertarget{sweep}{}
\subsection*{Supplementary Note 3\enspace How forgetting redirects a travelling mode}

With equal weights and common random draws, the first sweep is unchanged. Only the expiring records can then alter the next scores (equation~(\ref{eq:queue}) and \hyperlink{display5}{Fig.~5a}).

\paragraph*{Loss of attraction.}
Orient $\mathbf k$ so that motion is initially positive as in equation~(\ref{eq:V}). Write $[z,m]=\operatorname{Im}(\bar z m)$ for density and memory modes. With rectangular memory, $\dot z=-dz+bm$ and $\dot m=-rz-u$ where $u$ is the expiring activity mode. The phase current $J=[z,\dot z]=|z|^2\partial_t\arg z=b[z,m]$ obeys $\dot J+dJ=-b[z,u]$. Losing attraction ahead of a travelling band slows it, whereas losing attraction behind it favours forward motion (\hyperlink{display5}{Fig.~5e}).

\paragraph*{One-sweep criterion.}
Set $Y_t=[z_t,m_t]$ and let $u_t$ be the Fourier mode of the expiring record. Combining $m_{t+1}=m_t+v_{\mathbf k,t}-u_t$ with equation~(\ref{eq:step}) gives
\begin{equation}
 [z_t,z_{t+1}]=b\ell Y_t,\qquad
 Y_{t+1}=aY_t-[z_{t+1},u_t],\qquad
 a=E+(br/d)(\ell-E)>0 .
 \label{eq:s-step}
\end{equation}
Here $\ell\ge E$ because $\ell$ averages $e^{-dt}$ over a sweep. Dividing by $a^{t+1}$ and summing gives, for $b>0$,
\begin{equation}
 [z_\nu,z_{\nu+1}]<0
 \quad\Longleftrightarrow\quad
 \sum_{t=0}^{\nu-1}\frac{[z_{t+1},u_t]}{a^{t+1}}>Y_0 .
 \label{eq:turn}
\end{equation}
This criterion tests one step of the linearized field. In the pile, $V$ measures net phase motion over the 512 sweeps following the frame at sweep 512 after exchange.

\Needspace{6\baselineskip}
\pdfbookmark[1]{Note 4. Reversal triggered by local activity}{bookmarkrelay}
\hypertarget{relay}{}
\subsection*{Supplementary Note 4\enspace Reversal triggered by local activity}

With rectangular memory and $\beta=0.145$ from initialization, a site responded to at least eight topplings of its own in one sweep or a neighbour's signal. It reversed the order of four 64-sweep blocks, preserved their internal order and signalled its four neighbours. We allowed four relay steps per sweep and one response per site every 256 sweeps.
At the second burst (Extended Data Fig.~\ref{ed:relay}b,c), three copies shared random draws. The copies used no reordering, local reordering alone or the full relay. For display, we averaged $I_0$ along $y$ every eight sweeps and smoothed with a Gaussian (standard deviations 0.55 blocks and one frame).

\par\Needspace{11\baselineskip}
\pdfbookmark[1]{Note 5. Robustness and verification}{bookmarkscope}
\hypertarget{scope}{}
\subsection*{Supplementary Note 5\enspace Robustness and verification}

\Needspace{4\baselineskip}
\pdfbookmark[2]{System size and wavelength range}{si-matched}
\hypertarget{matched}{}\paragraph*{System size and wavelength range.}
At $\beta=0.30$, rectangular memory gave the highest oscillatory power and internal transport and one-stage memory the lowest in all 25 matched triplets. For each kernel, the largest mean power across sizes exceeded the smallest by less than 4\% at 12--96 sites and less than 8\% at 16--48 sites (Extended Data Fig.~\ref{ed:avalanche}a,b).
As band spacing grows beyond 48 sites, power can fall at 16--48 sites while rising at 12--96 sites. With rectangular memory, this occurred as $\beta$ rose from 0.25 to 0.30 at $L=512$ and after sweep 4,096 at $L=1{,}024$, $\beta=0.30$ (Extended Data Fig.~\ref{ed:avalanche}g).

\Needspace{4\baselineskip}
\pdfbookmark[2]{Avalanche transport}{si-localcheck}
\hypertarget{localcheck}{}\paragraph*{Avalanche transport.}
At $\beta=0.30$, $S_{21}$ increased from the main to the later window in all 25 piles (Extended Data Fig.~\ref{ed:avalanche}c). Across sizes, mean avalanche size with 0--2 nearby drains was 6.34--6.65 times that with at least 15. At $L=256$, frozen predictions fell less than 1\% below the five-pile means in all six bins (Extended Data Fig.~\ref{ed:avalanche}i).

\Needspace{4\baselineskip}
\pdfbookmark[2]{Band spacing across memory kernels}{si-spacing}
\hypertarget{spacing}{}\paragraph*{Band spacing across memory kernels.}
For Extended Data Table~\ref{ed:spacingtable} we used the five $L=512$ piles from Extended Data Fig.~\ref{ed:avalanche}d,e at $\beta=0.30$, independent of those in \hyperlink{display4}{Fig.~4b}. We initialized the field with density maps sampled every 32 sweeps over the last 256 unbiased sweeps for rectangular memory and all 2,048 for exponential filters initialized at zero. The fields evolved independently on two-site cells with half-sweep steps.
With one-stage memory, field fluctuations decayed while the pile retained a weak, broad spectrum with no clearly selected wavelength.

\Needspace{4\baselineskip}
\pdfbookmark[2]{Spatial and temporal resolution}{si-fieldcheck}
\hypertarget{fieldcheck}{}\paragraph*{Spatial and temporal resolution.}
One-sweep steps produced negative densities at $\beta=0.275$ and 0.30. We reran these cases with half-sweep steps without clipping (\hyperlink{display4}{Fig.~4b}). At $\beta=0.30$, quarter-sweep steps preserved both peaks. Doubling cell width from two sites to four shifted the main peak by one shell (64.0 to 56.9 sites). All five histories coarsened at both resolutions.
For two stages (Extended Data Table~\ref{ed:spacingtable}), cell widths of 4, 2 and $4/3$ sites gave spacings of 46.5, 56.9 and 56.9 sites over sweeps 4,097--8,192. The finest mesh ran only to sweep 8,192.

\Needspace{4\baselineskip}
\pdfbookmark[2]{Growth after release}{si-releasecheck}
\hypertarget{releasecheck}{}\paragraph*{Growth after release.}
Linear theory overestimated coherent growth in all 54 conditions (\hyperlink{display4}{Fig.~4e,f}). Predicted and measured rates differed in sign in 15 cases, including 12 whose pointwise 95\% intervals excluded zero. In independent tests of the 32-site mode across four sizes (Extended Data Fig.~\ref{ed:avalanche}f), linear interpolation between $\beta=0.125$ and 0.145 placed the zero of finite-time growth at $\beta=0.135$--0.137. Equation~(\ref{eq:pole}) predicts 0.1206.

\Needspace{4\baselineskip}
\pdfbookmark[2]{Reversal across sizes and amplitudes}{si-revcheck}
\hypertarget{revcheck}{}\paragraph*{Reversal across sizes and amplitudes.}
The 95\% bootstrap intervals for the fraction of piles with $V<0$ (\hyperlink{display5}{Fig.~5a}) were 1.2--6.5\% without exchange, 1.8--8.3\% for the middle exchange and 64.3--77.4\% for the end exchange. The paired difference between end and middle exchanges was 66.1 percentage points (95\% interval 58.3--73.2).
At $L=128$, 256 and 512, the end exchange gave $V<0$ in 91/128, 24/32 and 4/8 piles, respectively, compared with 8/128, 0/32 and 0/8 for the middle exchange (\hyperlink{display5}{Fig.~5c}).
We also required $V>0$ in the unchanged copy and at least one-third of the pre-exchange root-mean-square amplitude in both copies (sweeps $(512,1{,}024]$ after exchange versus the last 256 sweeps before exchange). This left 110 end-exchange and six middle-exchange reversals.

\Needspace{4\baselineskip}
\pdfbookmark[2]{Scope of verification}{si-proofcheck}
\hypertarget{proofcheck}{}\paragraph*{Scope of verification.}
We checked equation~(\ref{eq:mean}) on all 511 non-empty $3\times3$ layouts and tested all three kernels against the sweep map. Given the pricing rule, fixed-layout results and field equations, Supplementary Code~1 verifies the transport identities, linearization, dispersion relation and phase criterion in Lean. The discrete dispersion proof covers rectangular memory. Root selection and numerical tests fall outside these proofs.

\Needspace{5\baselineskip}
\begingroup
\small\setstretch{1.12}
\renewcommand{\refname}{Supplementary references}
\pdfbookmark[1]{Supplementary references}{supprefs}

\endgroup

\clearpage
\endgroup

\end{document}